# Online semi-synthetic fringe projection profilometry (OSS-FPP) for cross-domain learning with 60 experimental sample pairs

Guanlin Li[a], Yifan Wang[a,*], and Yidong Tan[a,*]

a State Key Laboratory of Precision Measurement Technology and Instruments, Department of Precision Instrument, Tsinghua University, Beijing, China.

*Corresponding authors: tanyd@tsinghua.edu.cn, wang_yf@mail.tsinghua.edu.cn

## Abstract

Deep learning recovers phase from a single fringe image, providing an effective route to high-speed three-dimensional measurement with fringe projection profilometry (FPP). However, neural networks often lose recovery accuracy or fail when the specimen, projection conditions, or imaging system changes. We propose online semi-synthetic training for single-frame FPP phase recovery (OSS-FPP) to address this cross-domain problem. Starting from measured height and registered white-light images from a single source domain, an inverse FPP model varies the projection frequency, radiometric conditions, and imaging conditions to continuously generate fringe–phase pairs online during training. The measured geometry and appearance are thus reused under different conditions to provide supervision across conditions. With the same network architecture, OSS-FPP trained using only 60 experimental sample pairs from sculptures achieves cross-domain accuracy comparable to conventional training with 40000 experimental sample pairs. It also transfers across optical systems to reconstruct BGA specimens with three-dimensional accuracy at the 4.5 μm level. Because OSS-FPP operates during data preparation for network training and is decoupled from the network itself, it is compatible with different phase recovery networks. Its low experimental data requirement, broad cross-domain applicability, and compatibility with different networks offer a new approach to cross-domain deep-learning-based three-dimensional measurement.

Keywords: fringe projection profilometry; online semi-synthetic training; cross-domain learning; data efficiency; single-frame phase recovery

## 1 Introduction

Fringe projection profilometry (FPP) encodes object surfaces with projected fringes, providing non-contact, dense measurements for industrial inspection and three-dimensional shape acquisition[1–3]. Phase is first recovered from the fringes recorded by a camera and then converted into surface height or three-dimensional coordinates using calibration. Neural networks learn fringe features from data to estimate phase or depth. They have been widely applied to key FPP tasks, including single-frame fringe demodulation[4–6], phase unwrapping[7], single-frame absolute three-dimensional measurement[8–10], and high-speed three-dimensional imaging[11]. Their cross-domain generalization nevertheless remains sensitive to changes in experimental conditions. Changes in projection frequency, ambient light, specimen type, or imaging system alter the fringe distribution. A mapping learned in the training domain, or source domain, may therefore produce larger recovery errors or fail entirely in the domain of the target measurements, or target domain[12].

Neural-network-based FPP phase recovery can be considered from the data and network perspectives. The data provide paired fringes and reference phases and determine which experimental conditions training can cover. Network generalization also improves with the amount of data, but acquiring large paired datasets is costly[13,14]. The network learns the mapping from fringes to phase and determines how information is extracted from fringes to estimate phase. When paired data cannot be acquired for each target domain, cross-domain recovery therefore follows two main approaches: constructing training samples across conditions at the data level, and improving the network's ability to use existing training information to recover target-domain phase.

At the data level, Zheng et al.[15] constructed a digital twin from experimental calibration and generated training samples through virtual scanning. Wang et al.[16] generated fringes using computer graphics and validated the use of simulated data in experimental FPP. Jin et al.[17] randomized fringe background, contrast, and frequency during generation and then fine-tuned the model with experimental images. Liu et al.[18] combined a digital twin with physical priors for phase unwrapping across frequencies and systems. Hybrid synthetic and experimental datasets can also improve phase demodulation[19]. These studies show that simulated data can supplement experimental training samples. However, fringes constructed from virtual scenes or analytical models may differ from experimental images in specimen appearance and imaging characteristics. Expanding condition coverage while preserving real specimen features is a direct way to further reduce the experimental training data required.

At the network level, Yin et al. embedded a learnable Fourier demodulation module into a network to introduce physical priors for fringe demodulation[20]. Li et al. combined multi-polarization imaging with physical constraints for single-exposure measurement of high-dynamic-range surfaces[21]. Feng et al. applied ensemble learning to fringe analysis to combine the outputs of multiple models[22]. Cai et al. transferred the feature extraction capabilities of a pretrained model to depth estimation from a single fringe image[23]. Li et al.[12] used a total of 1350 measured fringe images for self-supervised denoising pretraining of three expert networks. They then used a multi-expert architecture to learn representative experimental conditions and a gating network to weight the expert parameters according to the input. This approach handles changes in specimens, viewpoints, and projection conditions, improves adaptation to unseen measurement conditions, and provides an effective route to cross-domain single-frame structured-light three-dimensional imaging. However, multi-expert cross-domain learning still relies on training data from multiple representative experimental domains, making target-domain supervision difficult to obtain from a single source domain alone. These network-level methods improve fringe recovery through physical priors, feature transfer, and model fusion, offering different ways to improve network adaptability. A key question remains: can a small amount of experimental data from a single source domain enable a network to handle changes in specimens, projection conditions, and imaging systems, while making this cross-domain capability independent of a particular network architecture?

Fringe spacing, contrast, and brightness may change when the same specimen is measured at different projection frequencies, ambient light levels, or other experimental conditions, but its surface geometry remains unchanged in a common coordinate system. Measured height can therefore provide a common geometric basis for generating fringes and phases under different experimental conditions. An inverse model that generates fringe images from measured height would allow projection frequency, ambient light, and other conditions to be varied in simulation, producing fringe–phase pairs across experimental conditions from limited source-domain data. We call these samples semi-synthetic because they are generated from measured geometry and registered white-light images acquired under a single experimental condition. This approach repeatedly reuses a very small set of experimental data to generate an unlimited variety of semi-synthetic samples with the same underlying appearance under different conditions.

We therefore propose online semi-synthetic training for single-frame phase recovery in fringe projection profilometry (OSS-FPP). Starting from experimental data in a single source domain, the inverse FPP model converts measured height maps and registered white-light images into target-domain fringe–phase data under different experimental conditions. Once the inverse FPP model is integrated into the training data stream, each sampling operation randomly generates target-domain fringe–phase pairs, forming online semi-synthetic training. Because supervision across conditions is generated at the data level, OSS-FPP is decoupled from the phase recovery network architecture and can be integrated into different networks as a data-level training approach. With the simple, established ResUNet architecture, only 60 source-domain experimental sample pairs provide cross-domain accuracy comparable to training with 40000 experimental sample pairs. The method also achieves three-dimensional reconstruction accuracy at the 4.5 μm level in BGA measurements across optical systems.

# 2 Results

## 2.1 OSS-FPP

In FPP, projection frequency, the camera–projector angle, and working distance affect the local spatial frequency and phase encoding of fringes. Ambient light and specimen reflectance affect background intensity and modulation amplitude, thereby changing fringe contrast and the signal-to-noise ratio[12]. Projector current changes illumination intensity, while imaging response, blur, and noise further modify the intensity distribution recorded by the camera. The same specimen can therefore produce different fringe observations under different experimental conditions, while all observations correspond to the same surface in a common coordinate system, as shown in Fig. 1(a). This invariance of surface geometry allows measured height to provide a common basis for generation across conditions. The forward FPP process recovers surface height through fringe demodulation, phase unwrapping, and system calibration. Reversing this process allows the phases under different experimental conditions to be calculated from measured height and combined with the specimen appearance provided by registered white-light images to generate fringes, as shown in Fig. 1(b). Varying the generation parameters can thus produce matched fringe–phase pairs under different experimental conditions while preserving measured geometry and appearance.

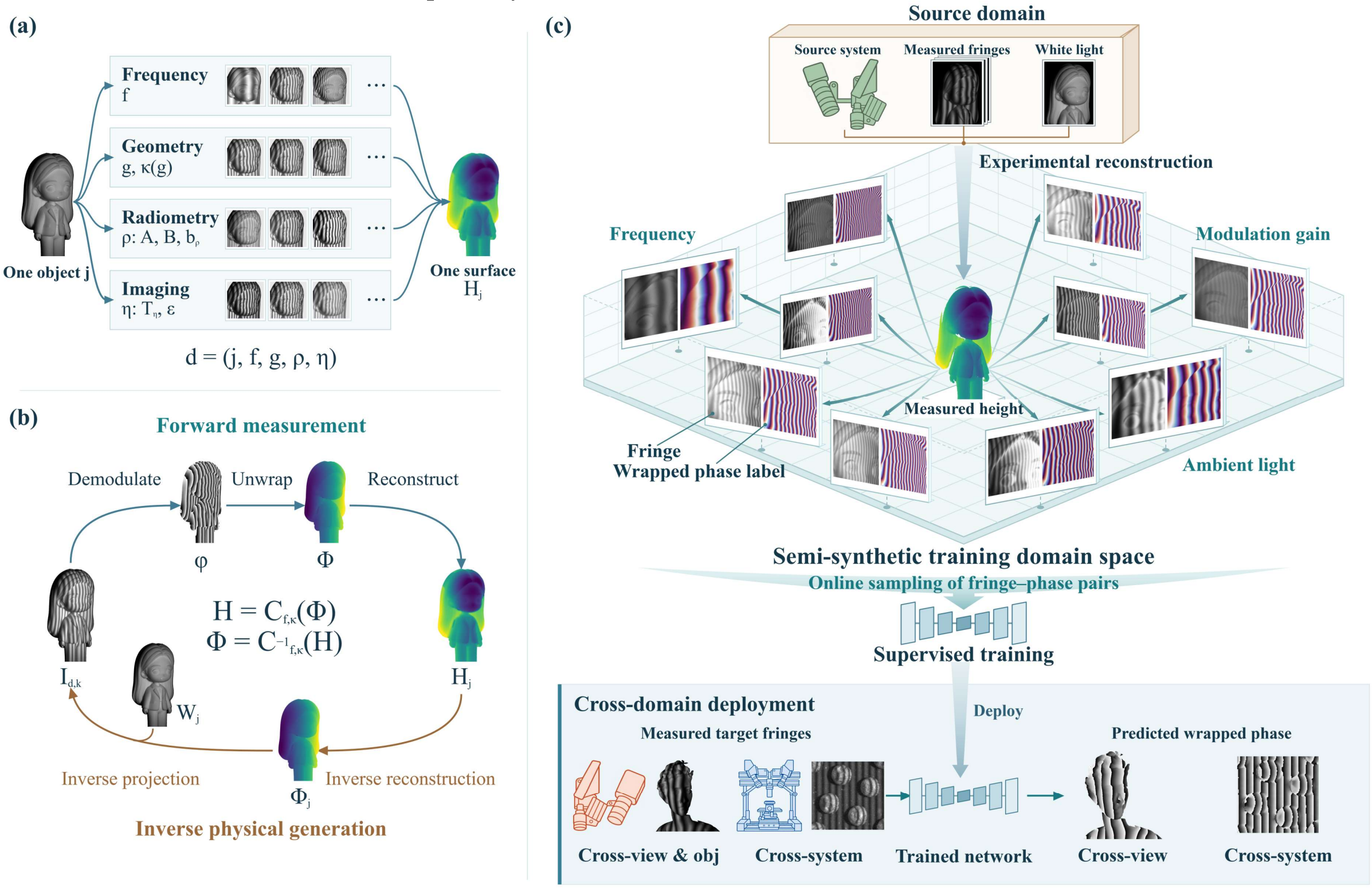

**Figure 1. Principle of cross-domain FPP phase recovery driven by online semi-synthetic training.** (a) Fringe observations of the same specimen under different frequency, geometric, radiometric, and imaging conditions correspond to the same surface in a common coordinate system. (b) The forward FPP process recovers height from fringes, whereas the inverse FPP model calculates phase from height and generates fringes. (c) Height is reconstructed from source-domain fringes and combined with registered white-light images to generate fringe–wrapped-phase pairs online in a continuous space of experimental conditions for supervised training. The trained network directly recovers wrapped phase from a single target-domain experimental fringe image.

The same set of measured geometry and registered white-light images from the source domain can thus repeatedly generate paired supervision under different experimental conditions in target domains. As shown in Fig. 1(c), the inverse FPP model is integrated into the training data stream. Projection frequency, ambient light, projector current, and imaging perturbations are resampled at each iteration, and the same parameter set is used to generate both the input fringe and reference wrapped phase. This process constitutes online semi-synthetic training. After training, the network directly estimates wrapped phase from a single target-domain experimental fringe image. The generation relationships are described in Materials and methods, and the network configurations and OSS training strategy are provided in Supplementary Sections S2 and S3. Comparisons between semi-synthetic and experimental data yield a mean SSIM of 0.9948, validating the high fidelity of the semi-synthetic data; details are provided in Supplementary Section S6 and Supplementary Figure S4.

We constructed sculpture and BGA datasets to evaluate OSS-FPP phase recovery under changes in projection frequency, camera viewpoint, ambient light, projector current, specimen, and measurement system. The experimental systems are shown in Supplementary Figure S1, and the detailed data split is provided in Supplementary Table S2.

The sculpture experiments use a fixed-focal-length imaging system. The static data cover projection frequencies of {15, 30, 45, 60}, camera–projector angles of {−24, −16, −7, +19, +21, +26, +34}, ambient light conditions of {none, left, right, both sides}, and projector currents of {2, 3, 4, 5, 6} A. Each acquisition uses 12-step phase shifting[2] to obtain the ground-truth wrapped phase. The complete static archive contains 967 680 sample pairs from 1120 domains with distinct experimental conditions. The dynamic archive covers speeds of {5, 25, 50} mm/s and frequencies of {30, 45, 60}, totaling 198 605 pairs. The sculpture evaluation accordingly comprises eight categories: source-domain, cross-frequency, cross-viewpoint, cross-ambient-light, cross-projector-current, cross-specimen, cross-motion-state, and compound-domain evaluation. The OSS-FPP source domain is fixed to camera A (+26°), a projector current of 4 A, and no additional illumination, with 720 pairs in total. Of these, data from 20 specimens provide 60 sample pairs for OSS-FPP training. The BGA experiments use a polarized bi-telecentric imaging system to evaluate recovery when both specimen category and measurement system change. The BGA dataset contains 1 440 static pairs and 2 360 dynamic pairs. BGA data are not used for training and are used only to evaluate reconstruction across systems. Together, the two datasets contain 1 170 085 pairs.

## 2.2 Cross-domain performance of OSS-ResUNet

OSS-FPP is decoupled from the architecture of the phase recovery network and is therefore theoretically compatible with any network architecture. It has been validated with a residual U-shaped network (ResUNet)[24], U-Net[25], Swin-Unet[26], SemiPhysicsNet[27,28], and a mixture-of-experts (MoE) model[12]. These five networks represent residual convolutional, basic U-shaped, Transformer, physics-informed interaction, and gated multi-expert architectures, respectively; details are provided in Supplementary Section S4. We use the established ResUNet architecture as an example. Because 60 experimental sample pairs are too few for conventional training to achieve even basic source-domain recovery accuracy, the conventional baseline in this section is trained using 5 source domains with a total of 2400 experimental sample pairs and is denoted Real-ResUNet. OSS-FPP instead uses only 1 source domain with 60 experimental sample pairs for online semi-synthetic training, producing OSS-ResUNet. Both models use the same network architecture to compare wrapped-phase recovery in the source and target domains. Training details and computational costs are provided in Supplementary Sections S2 and S3.

On 437 376 static sculpture sample pairs, Real-ResUNet and OSS-ResUNet achieve mean MAEs of 0.1905 and 0.0649 rad, respectively, corresponding to an approximately 3-fold improvement in phase recovery accuracy with OSS-ResUNet. Statistics for each experimental domain are provided in Supplementary Table S3. In the representative source-domain, single-factor, compound-condition, and cross-system BGA frames, OSS-ResUNet consistently achieves lower phase errors than Real-ResUNet, as visualized in Fig. 2. For the representative source-domain frame, the phase MAEs are 0.0209 rad for OSS-ResUNet and 0.0566 rad for Real-ResUNet. This improvement shows that the broader data coverage provided by online semi-synthetic supervision also improves source-domain accuracy. OSS-ResUNet achieves lower phase errors when frequency, viewpoint, ambient light, projector current, or specimen changes individually. Expanding the source domain through semi-synthetic generation therefore improves accuracy because the network encounters semi-synthetic data from these types of target domains during training. As shown in Fig. 2(c) and Supplementary Table S3, semi-synthetic generation does not directly change the specimen or camera viewpoint, yet the SS model still reduces errors in cross-specimen and cross-viewpoint evaluations. Varying projection frequency, fringe brightness, contrast, and imaging perturbations during online semi-synthetic training reduces the network's dependence on source-domain fringe features, allowing it to better handle unseen specimens and viewpoints. Under the compound change in frequency and viewpoint, the phase MAE decreases from 0.1239 to 0.0623 rad, as shown in Fig. 2(d). Figure 2(e) shows direct transfer from the sculpture system to the BGA telecentric system, changing specimen type, projection frequency, and imaging system simultaneously. In this representative frame, Real-ResUNet has a phase MAE of 0.5332 rad and completely fails to reconstruct the three-dimensional surface, whereas OSS-ResUNet retains reconstruction accuracies of 0.0782 rad and 10.2 μm. OSS-FPP thus enables a network trained only with experimental sculpture data to recover both phase and local height from BGA fringes, demonstrating its strong cross-domain capability.

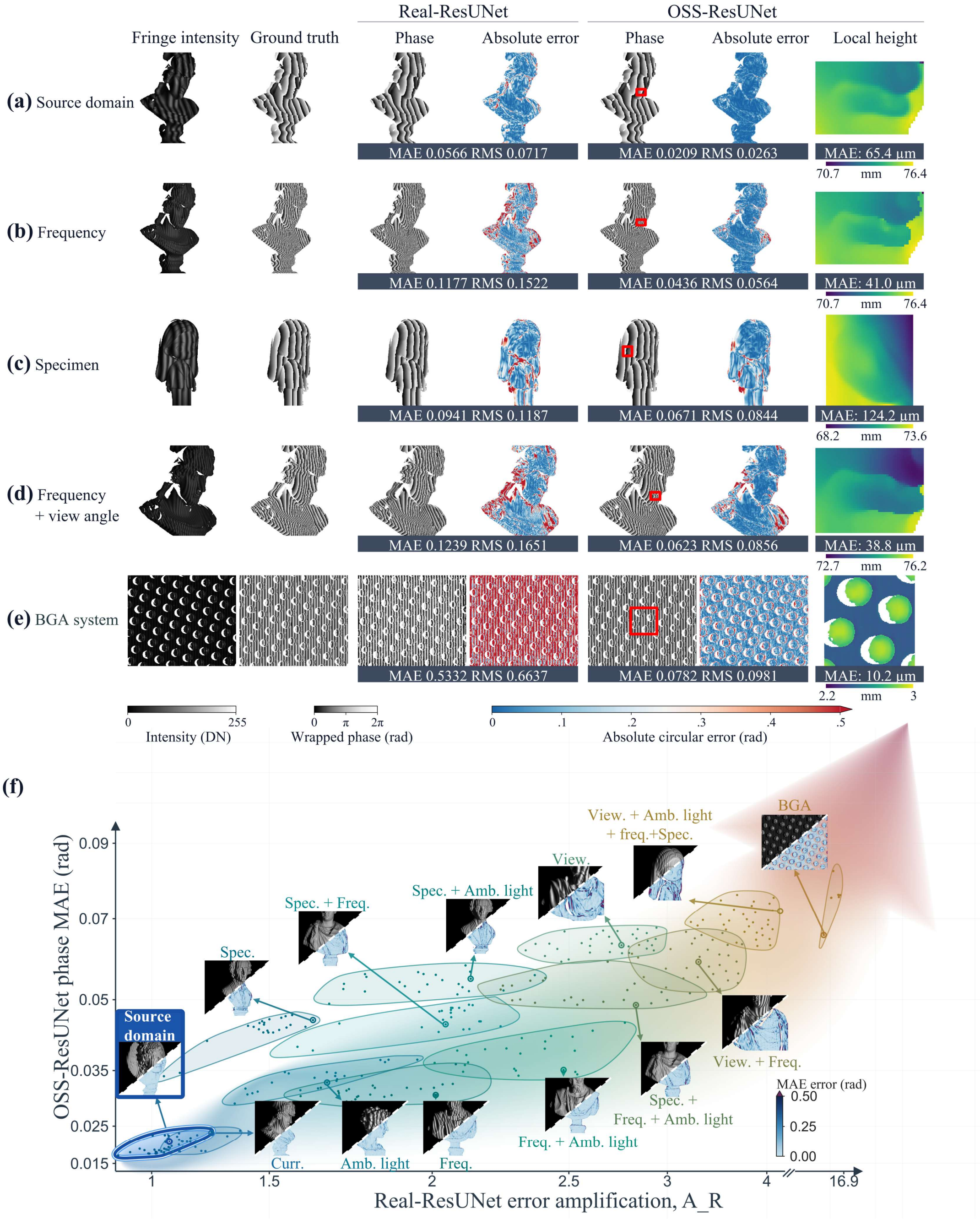

**Figure 2. Wrapped-phase and local-height reconstruction and overall phase recovery performance of ResUNet across experimental domains.** The upper panels (a–e) show the source domain, cross-frequency, cross-specimen, combined frequency and viewpoint changes, and cross-system BGA specimens, respectively. The columns labeled Real-ResUNet and OSS-ResUNet show the corresponding model predictions. Error annotations report phase MAE and RMS, and the final column shows height recovered by OSS-ResUNet and local height MAE in μm. (f) Overall phase recovery performance. The horizontal coordinate A_R is the mean phase MAE of Real-ResUNet for each acquisition group divided by its mean source-domain phase MAE (0.05015 rad). Real-ResUNet is trained with 2 400 experimental sample pairs; the vertical coordinate is the mean OSS-ResUNet phase MAE. Points represent experimental acquisition groups, and the colored envelopes summarize the central range of each domain distribution. Broad arrows indicate the overall trend. The upper-left and lower-right parts of each inset show measured intensity and the OSS-ResUNet absolute phase error, respectively.

To compare how different target conditions affect the source-domain model, Fig. 2(f) uses Real-ResUNet trained with 2 400 experimental sample pairs as a common reference. The error amplification factor A_R is the mean phase MAE of Real-ResUNet for each acquisition group divided by its mean source-domain phase MAE (0.05015 rad). A_R = 1 corresponds to the source-domain error level. Larger horizontal values indicate a greater increase in Real-ResUNet recovery error under the target conditions, whereas the vertical axis gives the mean OSS-ResUNet phase MAE.

As shown in Fig. 2(f), changes in projector current, ambient light, projection frequency, and specimen substantially degrade Real-ResUNet recovery. Its error under compound-domain conditions reaches several times the source-domain level, whereas OSS-ResUNet maintains low phase errors. The BGA evaluation further changes specimen shape, projection frequency, and imaging system simultaneously: the mean Real-ResUNet MAE rises to 0.7141 rad, or 14.2 times its source-domain error, while OSS-ResUNet maintains a mean MAE of 0.0732 rad. Thus, OSS-ResUNet retains high cross-system phase recovery accuracy even when the target conditions increase the error of a conventionally trained model by an order of magnitude.

## (a) Compound cross-domain recovery

To examine OSS-FPP under compound conditions, we constructed a progressive cross-domain path by adding changes in experimental conditions one at a time. As shown in Fig. 3(a), the path begins with a sculpture specimen used in training under the source-domain conditions. Each subsequent step retains all previous changes and adds changes in projector current, ambient light, projection frequency, and viewpoint in sequence. Finally, all four condition changes are retained, and the specimen is replaced with a sculpture not used in training. Along this path, the mean MAE over four held-out phase-shift steps increases from 0.053 to 0.324 rad for Real-ResUNet and from 0.020 to 0.069 rad for OSS-ResUNet, as shown in Fig. 3(b). Although errors increase for both methods as domain changes accumulate, the increase is much smaller for OSS-ResUNet. Comparing only the two nodes before and after the specimen replacement, the Real-ResUNet MAE rises from 0.158 to 0.324 rad, with extensive high-error regions. The OSS-ResUNet MAE increases only from 0.057 to 0.069 rad, retaining high reconstruction accuracy when multiple domain changes occur together.

To visualize OSS-FPP across all experimental domains, we plot the mean phase MAEs of Real-ResUNet and OSS-ResUNet on the horizontal and vertical axes, respectively. Maximum mean discrepancy (MMD)[29] quantifies the distribution difference between the fringe data under each experimental condition and the source-domain data. For the same specimen and experimental condition, every 100 consecutive sample pairs are represented by one point. Point color encodes MMD, with darker colors indicating larger differences from the source domain, as shown in Fig. 3(c). Darker points are concentrated in the upper-right region, indicating that phase recovery is generally more difficult as domain differences increase. The dashed line denotes $x = y$. All points lie below this line, showing that OSS-ResUNet reduces the phase error in every data group. Along the horizontal direction, points with larger MMD generally have larger Real-ResUNet errors, while the error growth of OSS-ResUNet is substantially suppressed. The larger the domain difference, the greater the accuracy improvement provided by OSS-FPP. Further analysis of compound-domain accuracy is provided in Supplementary Section S5.

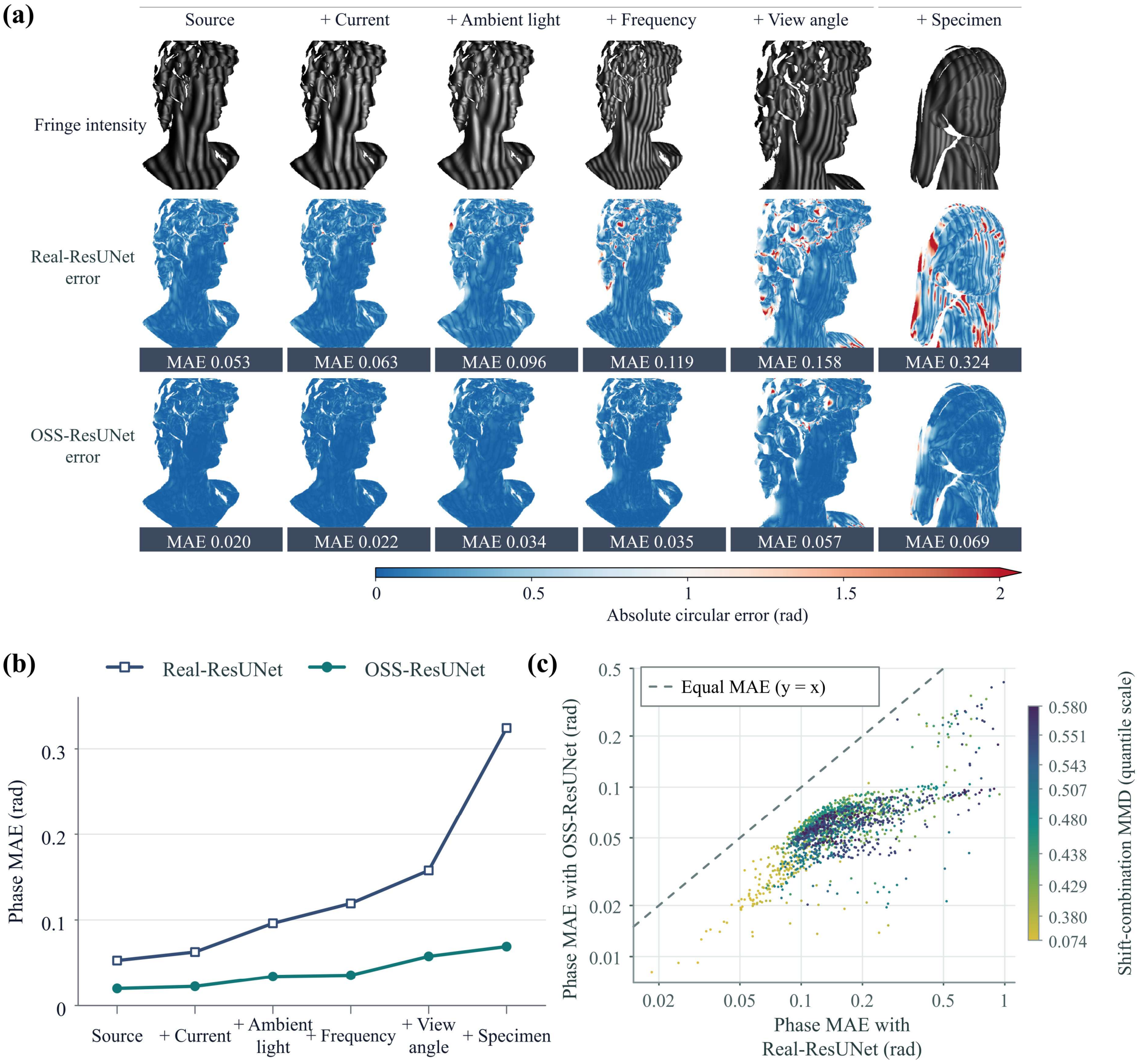

**Figure 3. Progressive compound-domain changes and overall phase recovery performance.** (a) Measured fringes and ResUNet phase errors as five domain factors are changed successively. (b) Mean phase MAE at each node. (c) Paired phase errors of ResUNet for measured fringe data with different domain distances. Each point represents the mean phase MAE over up to 100 sample pairs from the same specimen and combination of changed factors. Point color represents the median MMD, and the diagonal dashed line indicates equal MAE for the two models.

## (b) Cross-system BGA recovery

The source-domain data were acquired with a 35 mm fixed-focal-length lens system, whereas the target-domain BGA packages were measured with a bi-telecentric system, replacing white resin sculptures with metallic solder balls. Differences in fringe scale, imaging characteristics, and specimen reflectance between the two systems combine to produce a more pronounced distribution shift from the source data.

On the BGA dataset, OSS-ResUNet achieves a mean phase MAE of 0.0732 rad, corresponding to a height error of 4.5 μm,

and a mean RMS of 0.0912 rad. A representative result is visualized in Fig. 4. In Fig. 4(a), the strong reflection from metallic solder balls causes rapid changes in brightness and contrast, while their strongly curved surfaces produce pronounced fringe bending and compression. Phase is extracted using a multi-exposure method[30] to obtain the ground-truth height in Fig. 4(b). Real-ResUNet, trained only with experimental sculpture data, cannot adapt to these changes. Both the recovered solder-ball shapes and heights fail completely in Fig. 4(c), with extensive errors over the solder-ball regions in Fig. 4(d). In contrast, the solder-ball profiles and substrate height recovered by OSS-ResUNet in Fig. 4(e) closely match the fused reference. The errors in Fig. 4(f) are mainly confined to locally steep regions such as the solder-ball edges. The height MAEs of Real-ResUNet and OSS-ResUNet are 81.53 and 4.62 μm, respectively, corresponding to a 17.6-fold improvement in height measurement accuracy. The A–B profiles in Fig. 4(g) further show that OSS-ResUNet accurately recovers the top heights and spherical contours of the two solder balls, whereas Real-ResUNet deviates substantially from the reference.

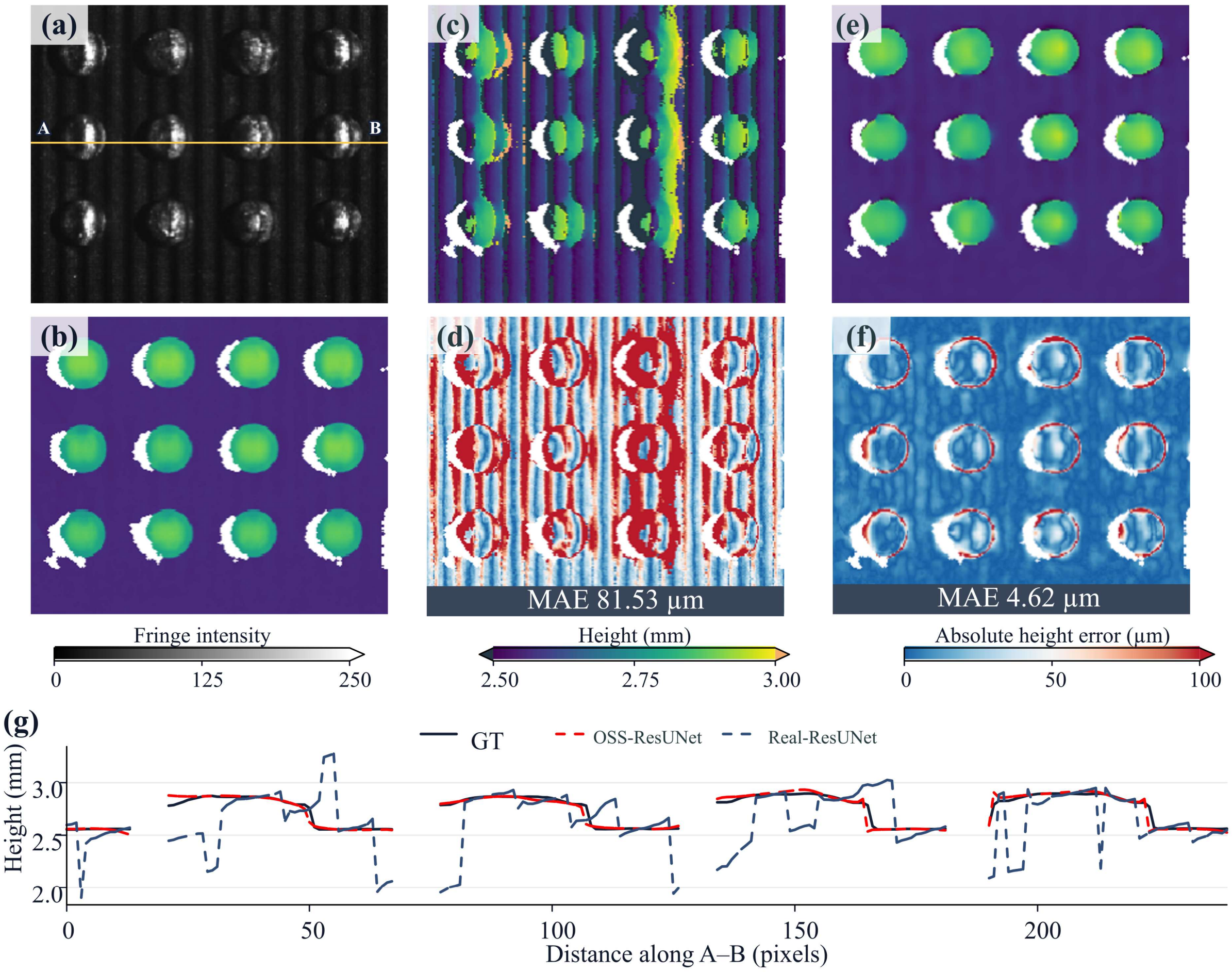

**Figure 4. Multi-frequency height reconstruction, absolute errors, and profiles along the same line for a representative BGA package.** (a) Measured fringe. (b) Reference fused using the multi-exposure method. (c, d) Height and error recovered by Real-ResUNet. (e, f) Height and error recovered by OSS-ResUNet. (g) A–B profiles.

## (c) Dynamic reconstruction

OSS-FPP incorporates random simulation of motion direction, enabling phase recovery across static and dynamic conditions. Dynamic OSS-ResUNet reconstructions at 5, 25, and 50 mm/s are shown in Fig. 5(a, b). The reconstructed shapes remain consistent across the three speeds. When the same procedure is applied to BGA packages, the solder balls protruding above the substrate are clearly resolved at each speed, as shown in Fig. 5(c). These dynamic results for sculptures and BGA packages show that OSS-ResUNet maintains good reconstruction accuracy across motion states.

We also evaluated the absolute dynamic reconstruction accuracy of OSS-ResUNet using a calibrated zirconia ceramic standard at 5, 25, and 50 mm/s. The standard contains six terrace levels; its measured fringes and reconstructed results are shown in Fig. 5(d). The ground-truth heights between adjacent levels are 100, 300, 501, 1000, and 3001 μm, with corresponding mean measurements over 15 sample pairs of 92.0, 288.6, 488.2, 982.5, and 3027.8 μm. The overall height MAE is 15.31 μm, demonstrating the dynamic three-dimensional reconstruction capability of OSS-ResUNet.

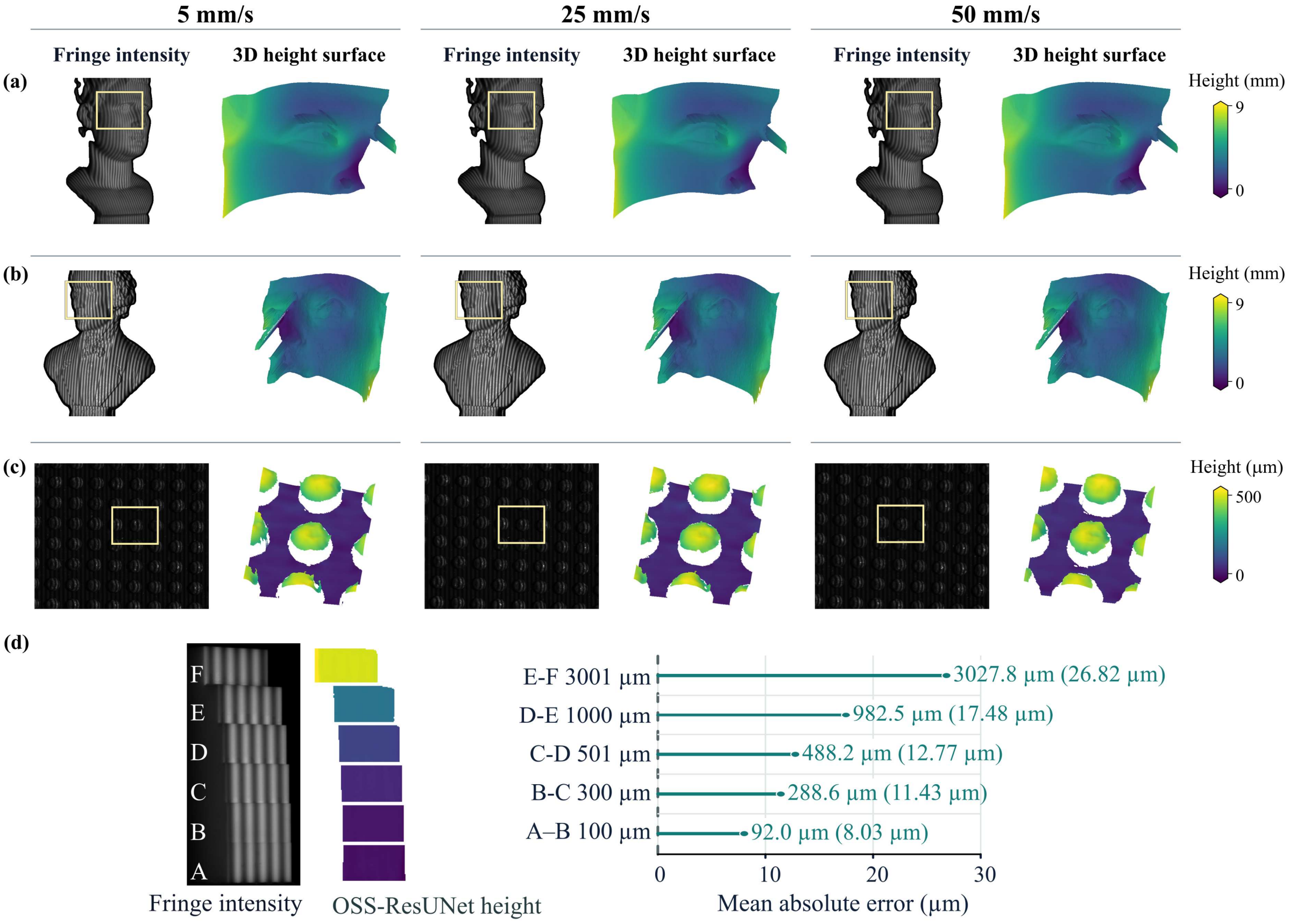

**Figure 5. Three-dimensional height reconstruction of sculptures, a BGA package, and a ceramic standard at motion speeds of 5, 25, and 50 mm/s.** (a, b) Sculpture specimens. (c) BGA package. (d) Measured fringes, reconstructed height, and five step-height measurements of the ceramic standard. Values in parentheses are mean absolute errors in μm.

## 2.3 Equivalent experimental dataset size

To quantify differences in experimental data requirements, we trained eight Real-ResUNet models with the same ResUNet backbone using 2 400 to 60 000 experimental sample pairs. OSS-ResUNet uses 60 experimental sample pairs. The results are shown in Fig. 6.

Increasing the amount of experimental training data reduces the cross-domain error of Real-ResUNet, but the accuracy gain varies across dataset sizes. With fewer than 20000 experimental training pairs, Real-ResUNet still has substantial phase errors in the target domains: the mean MAEs of the models trained with 2 400 and 3 840 experimental sample pairs are 0.1905 and 0.1981 rad, respectively. When the dataset increases to 20 000, 40 000, and 60 000 pairs, the MAE decreases to 0.0917, 0.0630, and 0.0580 rad, respectively. Cross-domain error therefore decreases overall as the dataset grows, but the accuracy gain from additional experimental data gradually diminishes. OSS-ResUNet trained with only 60 experimental sample pairs achieves cross-domain accuracy comparable to Real-ResUNet trained with 40 000 experimental sample pairs, requiring only 0.15% as much experimental data, an approximately 667-fold difference.

The error distributions in representative examples also show the data efficiency of OSS-ResUNet. In the five sculpture examples below the chart in Fig. 6, Real-ResUNet trained with smaller experimental datasets still produces extensive high-error regions. These regions become much smaller when the dataset increases to 40 000 and 60 000 pairs. OSS-ResUNet, using only 60 experimental sample pairs, produces similar error distributions. Its MAEs across the five examples range from 0.0561 to 0.0793 rad, all lower than those of Real-ResUNet trained with no more than 20 000 experimental sample pairs.

OSS-FPP and conventional training achieve comparable accuracy through different routes. The model trained with 40 000 experimental sample pairs expands condition coverage using experimental fringes acquired under 128 different experimental conditions. OSS-ResUNet instead reuses source-domain geometry and appearance to continuously generate fringe–phase supervision under different conditions. Specimen information remains the common basis throughout generation, while measurement conditions vary during training. The same source data can therefore continuously provide new samples across conditions, reducing repeated experimental acquisition.

These gains arise from the properties of OSS-FPP. Although only 60 experimental sample pairs are used for training, over 46,875 parameter updates the network encounters 3 000 000 distinct semi-synthetic fringe–phase pairs. This large volume of data gives even a standard network very strong generalization, enabling accurate phase recovery across specimens and systems that OSS-FPP cannot directly simulate.

The comparison between online and offline semi-synthetic training shows that the online approach achieves a lower cross-domain error under the same update budget. With the same ResUNet architecture and 46 875 parameter updates, a model trained on a fixed pool of 40 000 semi-synthetic pairs has a mean MAE of 0.0660 rad, compared with 0.0649 rad for online OSS-ResUNet, a further error reduction of approximately 1.7%. This result supports continuous online sampling for cross-domain training with limited source-domain data. The experimental settings and results are provided in Supplementary Section S9 and Supplementary Table S7.

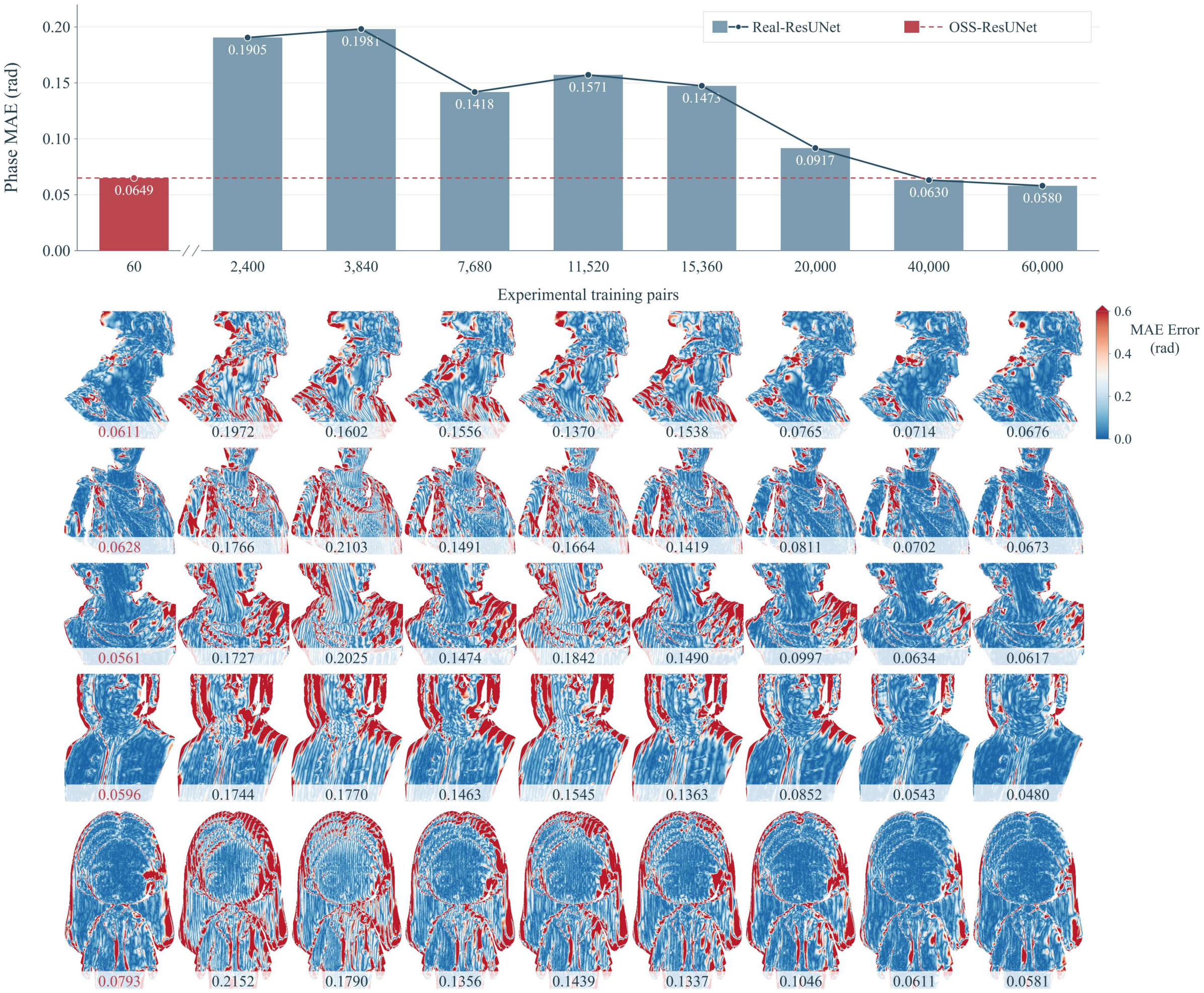

**Figure 6. Phase recovery performance with different amounts of experimental training data.** Eight Real-ResUNet models are trained using 2 400, 3 840, 7 680, 11 520, 15 360, 20 000, 40 000, and 60 000 experimental sample pairs, respectively, whereas OSS-ResUNet uses 60 experimental sample pairs. All models are evaluated on 437 376 static sample pairs. In the upper chart, blue bars and the blue line represent the mean Real-ResUNet MAE. The red bar on the left and the horizontal red dashed line represent the mean OSS-ResUNet MAE. Below are absolute phase error maps for five representative sculpture examples. Columns correspond to the training dataset sizes above, and each row uses the same input fringe. Numbers below the maps give the MAE of the displayed frame. All error maps share a color scale from 0 to 0.6 rad.

# 3 Discussion

## 3.1 Effect of the OSS-FPP semi-synthetic generation range

The ranges of the semi-synthetic parameters determine which fringe variations the network encounters during training. Figure 7 compares four training schemes to examine how the frequency and imaging-condition generation ranges affect cross-domain phase recovery. All four schemes use measured absolute phase at 45 cycles per image width as the reference for frequency scaling. They are evaluated on the same measured fringes at 15, 30, 45, and 60 cycles per image width, with 40 192 sample pairs at each frequency covering multiple compound-domain conditions. The full semi-synthetic scheme generates frequencies up to 90 cycles per image width, with a modulation gain of 0.4–1.6 and an ambient-light offset of 0–30 grayscale levels. The frequency-restricted scheme reduces the maximum generated frequency to 45 cycles per image width. The imaging-restricted scheme retains the original frequency range but narrows the modulation gain to 0.8–1.2 and the ambient-light offset to 0–10 grayscale levels. The fourth scheme restricts both frequency and imaging conditions.

As shown in Fig. 7(a), 15, 30, and 45 cycles per image width lie within the generation ranges of all four schemes, with mean phase MAEs of 0.0572–0.0916 rad. At a test frequency of 60 cycles per image width, both frequency-restricted schemes exceed their generation limits, and their MAEs rise from 0.0787 and 0.0812 rad to 0.1406 and 0.1495 rad, respectively. Both the full semi-synthetic scheme and the imaging-restricted scheme cover 60 cycles per image width, achieving MAEs of 0.0626 and 0.0911 rad, respectively, and retaining their cross-domain capability. With the same frequency generation range, the imaging-restricted scheme has larger errors than the full semi-synthetic scheme at all four test frequencies. At 15, 30, and 45 cycles per image width, the gaps between the two error curves are 0.0141–0.0160 rad, appearing as an overall upward shift. Predictions for the same specimen are visualized in Fig. 7(b).

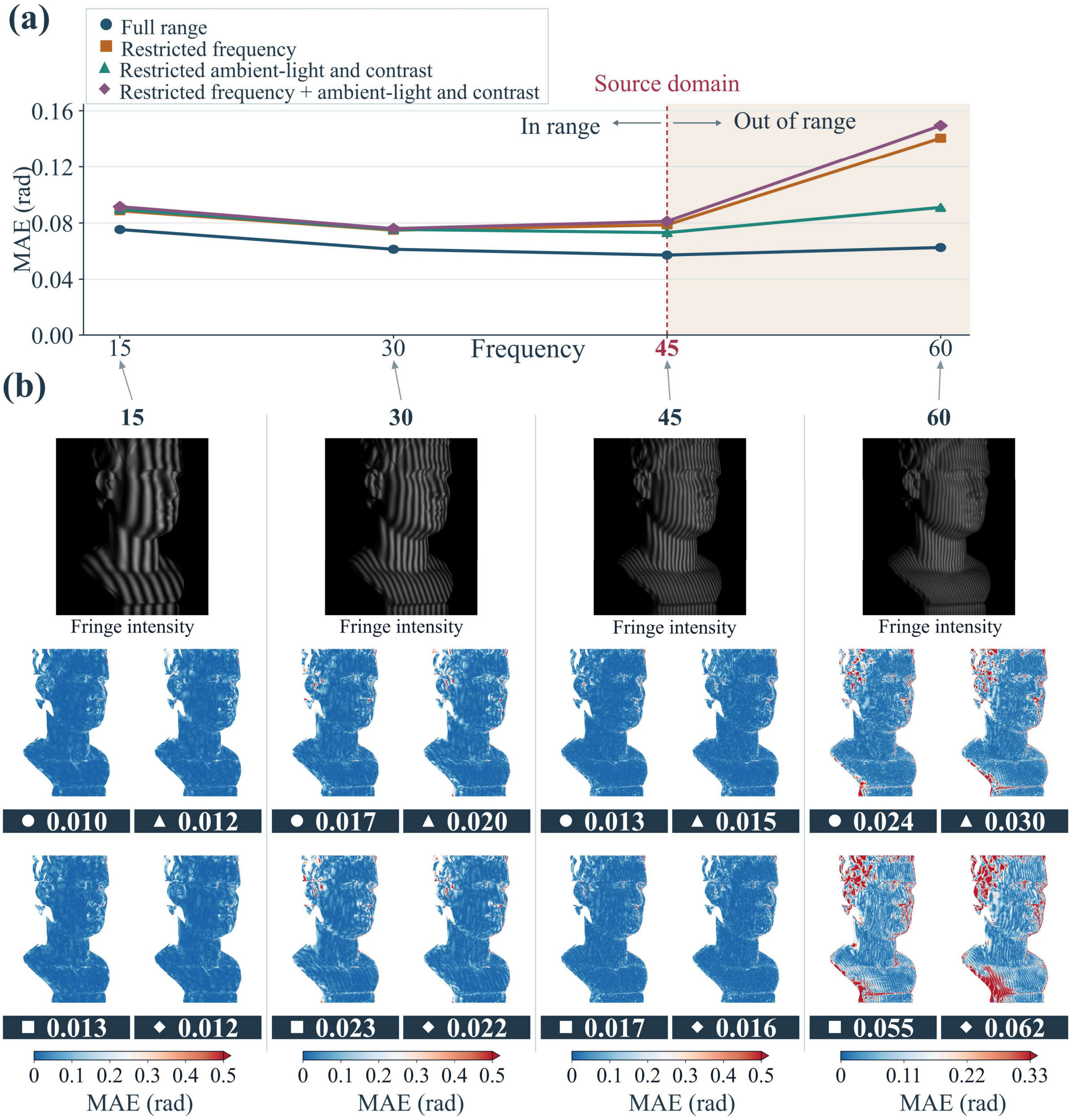

**Figure 7. Effect of the generation range on experimental phase recovery, with representative sculpture examples.** Four semi-synthetic generation ranges are compared. (a) Mean phase MAE at 15, 30, 45, and 60 cycles per image width. The dashed line marks 45 cycles per image width, the highest experimental training frequency and the generation limit of the frequency-restricted models. (b) Measured fringes and absolute circular phase errors for a representative sculpture. In each $2 \times 2$ group, the row-wise order from left to right and top to bottom is: full range, restricted ambient-light and contrast ranges, restricted frequency range, and both ranges restricted. At 15–45 cycles per image width, the error color-scale limit is 0.50 rad; at 60 cycles per image width, it is 0.33 rad.

These experiments show that the cross-domain phase recovery accuracy of OSS-FPP depends on how well semi-synthetic training covers the target measurement conditions. When target-domain fringe variations are adequately covered during training, the network more readily maintains low phase errors. When target conditions extend beyond the training coverage, the cross-domain performance of a standard ResUNet decreases directly. The semi-synthetic range should therefore be set for the expected measurement conditions, considering both the magnitude of each factor's variation and the combinations that may occur in practice. This allows limited source-domain experimental data to provide more targeted training samples for recovery under compound-domain changes.

## 3.2 Source geometry quality and calibration requirements

The accuracy of source-height measurements limits the geometric detail in semi-synthetic generation. The height used for generation is reconstructed from source-domain phase, and its accuracy is constrained by the source frequency, phase error, and camera–projector baseline[31,32]. Increasing the generation frequency in OSS-FPP only re-encodes the existing height; geometric detail absent from the source cannot be recovered by increasing the carrier frequency. The source frequency should therefore be as high as possible within the range that the system can reliably project, demodulate, and unwrap, together with a suitable camera–projector baseline for accurate source-height measurement. Higher frequencies increase phase sensitivity to height, but defocus and finite imaging bandwidth reduce high-frequency fringe modulation and increase phase noise[33]. Source-domain selection must therefore balance height sensitivity against the measured signal-to-noise ratio. The single-source cross-frequency generation analysis further supports selecting a reliable high source frequency within the stable operating range of the system to reduce high-frequency generation errors; details are provided in Supplementary Section S7 and Supplementary Figure S5.

OSS-FPP requires a calibration chain that both reconstructs height from phase and calculates phase from measured height. FPP calibration mainly uses phase–height models or triangulation models[34]. The former establish the phase–height relationship, whereas the latter reconstruct geometry using the camera–projector configuration. Both must provide a unique, stable inverse mapping or reprojection relationship over the valid measurement range. The randomness of OSS-FPP also provides some tolerance to perturbations. Source-error analysis shows that the generation parameters can compensate for global phase offsets and representable smooth source biases; details are provided in Supplementary Section S8 and Supplementary Figure S6.

### 3.3 Method limits and extension to other modalities

OSS-FPP currently generates fringes with an analytical model, and its ability to directly simulate changes in specimen geometry and optical systems remains limited. To examine the limits of cross-domain recovery, we constructed a wafer measurement test set and introduced three interferometric datasets, deformable mirror, flat mirror, and concave aspheric mirror, provided by Prof. Yao Hu's group at the Beijing Institute of Technology[35,36]. OSS-ResUNet, trained only with 60 experimental sculpture sample pairs, was directly applied to single-frame phase recovery on these data and compared with Real-ResUNet. The experimental settings and results are provided in Supplementary Section S10. OSS-ResUNet has substantially larger phase errors on the wafer and cross-modality interferometric data and does not retain the recovery accuracy obtained on sculptures and BGA specimens. These target conditions differ substantially from the source domain in the spatial distribution of objects, fringe modulation, or fringe formation mechanism, revealing gaps in the current semi-synthetic generation range. In the wafer images, the measurement targets occupy a small fraction of the image and are distributed sparsely, with extensive low-intensity, weakly modulated backgrounds. Their target scales, foreground occupancy, and fringe spatial distributions are not adequately covered by the current semi-synthetic generation. The large closed-fringe structures and complex local frequency distributions in the measured interferometric data are also not adequately covered. Future work could combine three-dimensional rendering tools such as Blender with appropriate optical imaging models to expand the semi-synthetic degrees of freedom from measured geometry and appearance. OSS-FPP is based on inverse modeling of the measurement physics: starting from a measured reconstruction of an object's state, controllable imaging conditions are varied to generate new observations and corresponding supervision. This idea extends beyond FPP to other imaging inverse problems with corresponding physical generative models. For example, Fizeau interferometry could use measured optical-path-difference maps as the object state, add reference tilt and defocus, and vary modulation and noise to generate paired interferometric intensity images and wrapped phases. Hu et al. have validated neural-network-based single-frame phase demodulation of measured interferograms[35,36]. Fourier ptychographic microscopy could use the specimen's complex amplitude reconstructed from multi-angle measurements to generate low-resolution intensity images under different illumination angles and pupil functions, with high-resolution amplitude and phase as supervision[37,38]. Accelerated magnetic resonance imaging could use fully sampled measured multi-coil k-space to construct inputs and references by varying the undersampling mask. The fastMRI dataset already uses retrospective undersampling to construct paired data[39].

These extensions share a common basis: reusing measured object information and a measurement model to generate observations and supervision under changing conditions. OSS-FPP validates this use of data for FPP. With only 60 source-domain experimental sample pairs, it achieves cross-domain accuracy comparable to training with 40 000 experimental sample pairs and maintains good recovery performance under compound conditions, across the BGA system, and in dynamic measurements. Converting limited measured information into a basis for continuously generating supervision across conditions can therefore reduce the dependence of cross-domain recovery on repeated experimental acquisition and offers a practical route to lowering the data requirements of deep-learning-based optical measurement.

## 4 Materials and methods

### 4.1 Measurement domains and forward model

A measurement domain is jointly defined by specimen identity and observation conditions. Let $j$ denote the specimen, $f$ the projection frequency in cycles per image width, $g$ the system geometry, $\kappa(g)$ the calibration for that geometry, $\rho$ the brightness, modulation, and ambient light, and $\eta$ the imaging response, blur, and noise. The corresponding measurement domain is written as:

$$d = (j, f, g, \rho, \eta), \quad \kappa = \kappa(g). \tag{1}$$

The same specimen corresponds to the same surface $H_j$ in a common coordinate system. Changes in $f$, $g$, $\rho$, or $\eta$ alter how fringes are formed by that surface, whereas a change in $j$ introduces both new geometry and new appearance.

The forward FPP chain relates observed intensity to surface height[1–3]. Let $x$ denote the camera pixel and $\delta_k$ the known phase shift at step $k$. The recorded fringe intensity is:

$$\begin{gathered} I_{d,k}(x) = T_\eta\{A_{j,g,\rho}(x) \\ + B_{j,g,\rho}(x)\cos[\Phi_{j,f,g}(x) + \delta_k]\} + \varepsilon_k(x), \end{gathered} \tag{2}$$

In this model, frequency and system geometry determine phase encoding, radiometric parameters determine fringe background and amplitude, and imaging parameters act on the intensity ultimately recorded by the camera. $A$ and $B$ denote background intensity and modulation amplitude, respectively, $\Phi$ is the absolute phase, $T\eta$ represents the imaging response and blur, and $\varepsilon$ is random observation noise.

Equal-step phase-shifting fringes are first demodulated into wrapped phase $\varphi$. The integer fringe order $n$ obtained from auxiliary frequencies then unwraps the phase into absolute phase:

$$\begin{gathered} \varphi_d = \text{atan2}(-\textstyle\sum_k I_{d,k}\sin\delta_k, \sum_k I_{d,k}\cos\delta_k), \\ \Phi_d = \varphi_d + 2\pi n_d. \end{gathered} \tag{3}$$

The absolute phase is converted into surface height through a phase–height mapping $C$ determined by projection frequency $f$ and system calibration $\kappa$:

$$H_{j,g}(x) = C_{f,\kappa}(x, \Phi_{j,f,g}(x)). \tag{4}$$

Measured height can be transformed back into phase under target-domain experimental conditions only if height and phase have a one-to-one correspondence within the valid calibration range. Inverse generation can therefore use a camera–projector geometric model[40], a fractional phase–height function[41], or a polynomial that is monotonic over the working range[42] as the calibration mapping.

For a fixed specimen $j$ and geometric configuration $g$, the phases at frequencies $f_1$ and $f_2$ should reconstruct the same surface through their respective calibration mappings:

$$\begin{gathered} C_{f_1,\kappa}(x, \Phi_{j,f_1,g}(x)) \\ = C_{f_2,\kappa}(x, \Phi_{j,f_2,g}(x)) = H_{j,g}(x). \end{gathered} \tag{5}$$

Surface height thus provides the common basis for converting phase encoding between frequencies. The relationship between forward reconstruction and inverse generation is shown in Fig. 1.

## 4.2 Inverse generation and online supervision

Inverse generation uses registered measured height $H_j$ and white-light image $W_j$ as common anchors. The geometric branch uses the former to preserve surface geometry, and the radiometric branch uses the latter to preserve the specimen's radiometric appearance. The generator first converts measured height into target phase using the target frequency and calibration. It then combines that phase with measured appearance to obtain fringes from the same surface under the specified observation conditions.

The geometric branch first calculates the absolute phase corresponding to measured height from the target frequency $f$ and calibration parameters $\kappa$:

$$\Phi_{j,f,g}(x) = C_{f,\kappa}^{-1}(x, H_{j,g}(x)). \tag{6}$$

The inverse calibration in Eq. (6) and the forward mapping form a height–phase–height loop within the same valid calibration range, ensuring that the generated phase still corresponds to the original measured surface.

The radiometric branch separates background intensity and modulation amplitude from measured white-light, dark-field, and source phase-shifting images, so that condition changes are based on the specimen's real reflective appearance. Let $K_j$ denote the measured dark-field image and $L_j = W_j - K_j$ the white-light image after dark-field subtraction. Pixel coefficients $\alpha_j$ and $\beta_j$ are estimated from the source phase-shifting sequence so that background and amplitude satisfy $A_j^0 = K_j + \alpha_j L_j$ and $B_j^0 = \beta_j L_j$, respectively. After sampling a brightness gain $s_a$, modulation gain $s_\beta$, and ambient-light field $b\rho$, the corresponding background and amplitude are:

$$\begin{aligned} A_{j,g,\rho} &= s_a A_{j,g}^0 + b_\rho, \\ B_{j,g,\rho} &= s_a s_b B_{j,g}^0. \end{aligned} \tag{7}$$

The geometric branch provides phase structure, while the radiometric branch provides background and modulation. Together, they determine the generated fringe. Substituting the phase from inverse calibration and the background and amplitude in Eq. (7) into the fringe imaging model, and omitting the pixel coordinate $x$, gives:

$$\begin{aligned} \tilde{I}_{d,k} = T_\eta\{&A_{j,g,\rho} \\ &+ B_{j,g,\rho}\cos[C_{f,\kappa}^{-1}(H_{j,g}) + \delta_k]\} + \varepsilon_k. \end{aligned} \tag{8}$$

Equation (8) takes measured height and appearance as common inputs and randomly varies the frequency, radiometric parameters, and imaging parameters from the source-domain experimental settings to generate paired fringes and phases under the corresponding experimental conditions. The same measured specimens can therefore generate paired samples under multiple observation conditions without repeated acquisition.

Online supervision recombines specimens and experimental conditions at each training iteration, so generation coverage accumulates during training. Let $z = (f, \kappa, \rho, \eta, \delta)$ denote the condition vector. At iteration $t$, specimen $j_t$ is selected and experimental conditions $z_t$ are sampled to generate a single fringe image, reference supervision, and valid mask:

$$\begin{aligned} z_t &\sim p(z \mid j_t), \\ (\tilde{I}_t, y_t, M_t) &= G(H_{j_t}, W_{j_t}; z_t). \end{aligned} \tag{9}$$

Online resampling allows a limited set of measured specimens to continuously provide new combinations of experimental conditions. Generating $B_s$ samples at each iteration yields $T \times B_s$ training samples over $T$ iterations, while measured height and white-light appearance remain the common anchors. The generator constructs paired supervision only during training. After training, the network directly takes a single measured fringe image and outputs wrapped phase. Figure 1(c) shows the connection between continuous condition sampling, supervised training, and cross-domain inference.

## Code availability

The code supporting the findings of this study is available from the corresponding authors upon reasonable request.

## Data availability

The data supporting the findings of this study are available from the corresponding authors upon reasonable request.

## Acknowledgements

This work was supported by the Industrial Foundation Rebuilding and High-Quality Development of Manufacturing Program of the Ministry of Industry and Information Technology of China (Grant No. ZC25T320052-124) and the National Natural Science Foundation of China (No. 52505606). We thank Prof. Yao Hu's group at the Beijing Institute of Technology for supporting the interferometric datasets.

## Author contributions

Guanlin Li — Conceptualization, Writing – original draft, Writing – review & editing, Methodology, Software, Investigation, Data curation, Formal analysis, Visualization.

Yifan Wang — Writing – original draft, Writing – review & editing, Data curation, Formal analysis, Validation, Resources, Funding acquisition, Supervision, Project administration.

Yidong Tan — Investigation, Data curation, Validation, Visualization, Resources, Funding acquisition, Supervision, Project administration.

## Competing interests

The authors declare no competing interests.